\documentclass[12pt]{amsart}
\usepackage{amsmath,amssymb,cite,enumerate,graphicx,hyperref}

\hypersetup{pdftex,colorlinks=true,allcolors=blue}
\usepackage[all]{hypcap}

\usepackage[foot]{amsaddr}
\usepackage[sc]{mathpazo}

\DeclareMathAlphabet\mathsfbi{T1}{phv}{b}{it}

\numberwithin{equation}{section}

\newcommand\BV{\boldsymbol} 
\newcommand\BM{\mathsfbi} 

\newcommand\dif{\,\mathrm{d}}
\newcommand\parderiv[2]{\frac{\partial #1}{\partial #2}}
\newcommand\Dderiv[2]{\frac{\mathrm D #1}{\mathrm D #2}}
\newcommand\coll{\,\mathcal C}
\newcommand\RR{\mathbb R}
\newcommand\bbS{\mathbb S}

\newcommand\Hside{\,\Theta}
\DeclareMathOperator\trace{\mathrm{tr}}

\newcommand\myatop[2]{\genfrac{}{}{0pt}{}{#1}{#2}}

\begin{document}

\author[Rafail V. Abramov]{Rafail V. Abramov}

\address{Department of Mathematics, Statistics and Computer
  Science, University of Illinois Chicago}

\email{abramov@uic.edu}

\title[Decay of momentum and pressure fluctuations]{Decay of momentum
  and pressure fluctuations in the hard sphere collision integral}

\begin{abstract}
It is known that, in a system of i.i.d.~hard spheres, their momentum
and pressure moments are preserved by the Boltzmann collision
integral. Here we examine the scenario where the hard spheres are
non-i.i.d.; instead, their momentum and pressure moments fluctuate
around common averages. We discover that small fluctuations of both
moments are damped at the same linear rate, which is independent on
the fluctuation, and equals $5/6$ of the stress damping rate of the
Boltzmann collision integral. This finding may help explain some
aspects of behavior of compressible gas flows at low Mach numbers.
\end{abstract}

\maketitle

\section{Introduction}

It is well known that, in a system of independent, identically
distributed (i.i.d.) hard spheres, their average momentum and kinetic
energy are preserved by the Boltzmann collision integral
\cite{Gra,CerIllPul}.  This happens because the spheres can only
exchange the momentum and energy during their collisions, and, them
being statistically identical, there is no reason why a sphere would
statistically gain or lose either momentum or energy.

A direct consequence of this property is that the pressure transport
equation \cite[Section~2.2]{Gols} for the gas of such spheres, as
derived from the Boltzmann equation, includes no direct effects from
the collision integral, and consists only of the advection, the
compressibility effect from the velocity divergence, and the heat
flux, which is a skewness property of a sphere's velocity
distribution. The effect of the heat flux manifests at scales
comparable to the mean free path of a sphere, which is typically much
smaller than the characteristic size of the gas flow (i.e.~low Knudsen
number). Thus, at normal conditions, the pressure equation has no
significant dissipation effects in it.  Moreover, in the absence of
the heat flux, the density and pressure equations together preserve
the entropy of the flow, which causes the gas to compress when its
temperature increases, and vice versa \cite{Abr28}.

Conversely, it is known from observations that, at low Mach numbers,
gases expand when their temperature increases, while their pressure
tends to remain equilibrated. However, the Boltzmann collision
integral offers no explanation for such a pressure behavior; one would
assume that there must be a damping effect in the pressure equation,
but there is seemingly nowhere such an effect could feasibly manifest
from. As a result, numerous models with the pressure equation chosen
empirically to match the observed behavior where developed throughout
the 20th century
\cite{Bou2,Ric22,OguPhi,RehBau,Dur,Hor,MlaTsuNag,MatOhbMun}; yet, the
molecular-kinetic reason for the observed pressure equilibration
remained unknown.

The rationale behind this work is based upon the fact that, even if a
momentum or pressure damping effect hides in the collision integral,
it is impossible to observe it with i.i.d.~spheres, for the reasons
above. Hence, we assume that the momentum and pressure moments of the
spheres fluctuate around their background states, rather than being
identical. Remarkably, once the spheres become non-i.i.d., the hard
sphere collision integral reveals its momentum and pressure damping
effects.

\section{The system}

We examine the system of $N$ identical hard spheres of diameter
$\sigma$. The spheres can collide with each other as follows: when
their locations are separated by the distance $\sigma$, their
velocities $\BV v$ and $\BV w$ are instantaneously transformed into
$\BV v'$ and $\BV w'$, respectively, via
\begin{equation}
\label{eq:vw}
\BV v'=\BV v+\BV n^2(\BV w-\BV v),\qquad\BV w'=\BV w+\BV n^2(\BV v-\BV
w).
\end{equation}
Above, $\BV n$ is the unit vector parallel to the line connecting the
centers of the two colliding spheres, while $\BV n^2=\BV n\BV n^T$
refers to the outer product of two vectors. The mapping in
\eqref{eq:vw} is an involution, and preserves the total momentum and
kinetic energy of the pair \cite{Gra,CerIllPul}.

The velocity $\BV v$ of each sphere $i$ is distributed via the
probability density $f_i(\BV v)$, with the transport equation
\begin{subequations}
\label{eq:f_transport}
\begin{equation}
\parderiv{f_i}t+\BV v\cdot\parderiv{f_i}{\BV
  x}=\sum_{\myatop{j=1}{j\neq i}}^N\coll[f_{ij}],
\end{equation}
\begin{equation}
\coll[f_{ij}]=\sigma^2\int_{\RR^3}\int_{\bbS^2}\BV n\cdot(\BV w-\BV v)
\Hside\big(\BV n\cdot(\BV w-\BV v)\big)\big(f_{ij}(\BV v',\BV w')-
f_{ij}(\BV v,\BV w)\big)\dif\BV n\dif\BV w,
\end{equation}
\end{subequations}
where $f_{ij}(\BV v,\BV w)$ is the joint density of the $ij$-pair of
spheres. The $\dif\BV n$-integration is computed over the unit sphere
$\bbS^2$; the Heaviside function $\Hside\big(\BV n\cdot(\BV w-\BV
v)\big)$ confines the integration to the hemisphere around $\BV w-\BV
v$, which describes the incident collision configuration. For more
details on \eqref{eq:f_transport}, refer to
\cite[Chapter 2]{CerIllPul}.

The number density $\rho_i$, average velocity $\BV u_i$, pressure
matrix $\BM P_i$ and pressure $p_i$ of each sphere are defined as the
following velocity moments of $f_i$:
\begin{equation}
\label{eq:rho_u_P}
\rho_i=\int_{\RR^3}f_i(\BV v)\dif\BV v,\quad \BV u_i=\frac 1{\rho_i}
\int_{\RR^3}\BV vf_i(\BV v)\dif\BV v, \quad \BM P_i=\int_{\RR^3}(\BV v
-\BV u_i)^2f_i(\BV v)\dif\BV v,\quad p_i=\frac 13\trace(\BM P_i).
\end{equation}

\subsection{Simplifying assumptions}

In what follows, we assume that, for a given $\rho_i$, $\BV u_i$ and
$\BM P_i$, the corresponding density $f_i(\BV v)$ is the ellipsoidal
Gaussian density:
\begin{equation}
\label{eq:f_G}
f_i(\BV v)=\frac{\rho_i^{5/2}}{(2\pi)^{3/2}\det(\BM P_i)}\exp\left(-
\frac\rho 2\BM P_i^{-1}:(\BV v-\BV u_i)^2\right),
\end{equation}
where ``$:$'' refers to the Frobenuis product. This approximation
maximizes the Boltzmann--Shannon entropy subject to the constraints
$\rho_i$, $\BV u_i$ and $\BM P_i$ (which is consistent with
Boltzmann's \textsl{H}-theorem) and is used e.g.~in the
Bhatnagar--Gross--Krook simplified collision model \cite{Hol66}.
Further, we assume that the joint density $f_{ij}(\BV v,\BV w)$ of the
two spheres is the product of $f_i(\BV v)$ and $f_j(\BV w)$,
\begin{equation}
f_{ij}(\BV v,\BV w)=f_i(\BV v)f_j(\BV w),
\end{equation}
i.e.~the spheres are distributed independently, but not identically.
This is a standard assumption used in kinetic theory
\cite{CerIllPul,Gra}.

To focus on the damping effect of the collision integral, below we
assume that none of the moments in \eqref{eq:rho_u_P} depend on the
spatial location of a sphere, so that the advection effects in
\eqref{eq:f_transport} vanish. In addition, we assume that small
fluctuations of the momentum and pressure occur around the
Maxwell--Boltzmann background state with zero velocity, density
$\rho$, and pressure matrix $\BM P=p\BM I$, where $p$ is the pressure.

To isolate the momentum damping effect of the collision integral, we
will assume that the densities $f_i(\BV v)$ differ only in the
velocities $\BV u_i$, while their densities and pressure matrices are
at their equilibrium values, i.e.~$\rho_i=\rho$, and $\BM P_i=p\BM I$.
Similarly, to isolate the pressure damping effect of the collision
integral, we will assume that the densities $f_i(\BV v)$ differ only
in the pressure matrices $\BM P_i$, while their densities and
velocities are at their equilibrium values, i.e.~$\rho_i=\rho$, and
$\BV u_i=\BV 0$. In both scenarios, we will assume that the
fluctuations around the background state are small enough so that the
leading order term of the Taylor expansion provides sufficient
accuracy.

\section{Computation of the momentum damping rate}

Under the simplifying assumptions above, the momentum equation for the
$i$-th sphere is obtained by integrating \eqref{eq:f_transport}
against $\BV v\dif\BV v$:
\begin{subequations}
\begin{equation}
\label{eq:u_transport}
\parderiv{(\rho\BV u_i)}t=\coll_i[\BV u]=\sum_{\myatop{j=1}{j\neq i}
}^N\coll_{ij}[\BV u],
\end{equation}
\begin{equation}
\label{eq:colliju0}
\coll_{ij}[\BV u]=\sigma^2\int_{\RR^6}\int_{\bbS^2}\BV n\cdot(\BV w-
\BV v)\Hside\big(\BV n\cdot(\BV w-\BV v)\big)(\BV v'-\BV v)
f_i(\BV v)f_j(\BV w)\dif\BV n\dif\BV v\dif\BV w,
\end{equation}
\end{subequations}
where we changed $(\BV v',\BV w')\to(\BV v,\BV w)$ in the integral for
$f_{ij}(\BV v',\BV w')$.  Substituting \eqref{eq:vw} into
\eqref{eq:colliju0} yields
\begin{equation}
\BV v'-\BV v=\BV n^2(\BV w-\BV v),
\end{equation}
and subsequently the collision integral is written as
\begin{equation}
\coll_{ij}[\BV u]=\sigma^2\int_{\RR^6}\int_{\bbS^2}\big(\BV n\cdot(\BV
w-\BV v)\big)^2\BV n\Hside\big(\BV n\cdot(\BV w-\BV v)\big)f_i(\BV v
)f_j(\BV w)\dif\BV n\dif\BV v\dif\BV w.
\end{equation}
The integral over $\dif\BV n$ alone is
\begin{equation}
\label{eq:int_dn}
\int_{\bbS^2}\big(\BV n\cdot(\BV w-\BV v)\big)^2\BV n\Hside\big(\BV n
\cdot(\BV w-\BV v)\big)\dif\BV n= \frac\pi 2\|\BV w-\BV v\|(\BV w-
\BV v),
\end{equation}
which can be computed by switching to the spherical coordinates. The
collision integral subsequently becomes
\begin{equation}
\label{eq:colliju}
\coll_{ij}[\BV u]=\frac{\pi\sigma^2}2\int_{\RR^6}\|\BV w-\BV v\|(\BV w-
\BV v) f_i(\BV v)f_j(\BV w)\dif\BV v\dif\BV w.
\end{equation}
According to the assumptions above, \eqref{eq:f_G} is set to
\begin{equation}
\label{eq:f_ui}
f_i(\BV v)=\frac{\rho^{5/2}}{(2\pi p)^{3/2}}\exp\left(-\frac{\rho\|\BV
  v-\BV u_i\|^2}{2p}\right),
\end{equation}
i.e.~the spheres are only different in their average velocities $\BV
u_i$.  With \eqref{eq:f_ui}, the collision integral
\eqref{eq:colliju}, in the leading order with respect to $\BV u_j-\BV
u_i$, is
\begin{equation}
\label{eq:colliju2}
\coll_{ij}[\BV u]=\frac{8\sigma^2\sqrt{\pi\rho p}}3\rho(\BV u_j-\BV
u_i).
\end{equation}
The calculation of \eqref{eq:colliju2} from \eqref{eq:colliju} is
given in the Appendix.  Next, we introduce the background kinetic
temperature $\theta=p/\rho$, and the average velocity $\BV{\bar u}$
via
\begin{equation}
\BV{\bar u}=\frac 1N\sum_{i=1}^N\BV u_i.
\end{equation}
The total collision integral $\coll_i[\BV u]$ in
\eqref{eq:u_transport} becomes
\begin{multline}
\coll_i[\BV u]=\sum_{\myatop{j=1}{j\neq i}}^N\coll_{ij}[\BV u]=\frac{8
  \sigma^2\rho^2\sqrt{\pi\theta}}3\sum_{\myatop{j=1}{j\neq i}}^N(\BV
u_j-\BV u_i)=\frac{8\sigma^2\rho^2\sqrt{\pi\theta}}3\Bigg(\sum_{j=1}^N
\BV u_j-N\BV u_i\Bigg)\\=\frac{8N\sigma^2\rho^2\sqrt{\pi\theta}}3
(\BV{\bar u}-\BV u_i).
\end{multline}
To eliminate $N$, we rescale $\rho$ so that it becomes the mass
density, $\rho\to Nm\rho$, where $m$ is the mass of each sphere:
\begin{equation}
\coll_i[\BV u]=\frac{8\sigma^2\rho\sqrt{\pi\theta}}{3m}\rho(\BV{\bar u
}-\BV u_i).
\end{equation}
The momentum fluctuations are damped at the rate
\begin{equation}
\label{eq:damping_rate}
\alpha=\frac{8\sigma^2\rho\sqrt{\pi\theta}}{3m},
\end{equation}
which is independent on the fluctuation. Remarkably, $\alpha$ equals
$5/6$ of the usual stress damping rate in the Boltzmann collision
integral \cite[Eqs.~(5.17) and (A3.54)]{Gra}.

\section{Computation of the pressure damping rate}

Similarly to \eqref{eq:u_transport}, the pressure equation for the
$i$-th sphere is obtained by integrating \eqref{eq:f_transport}
against $\|\BV v\|^2\dif\BV v/3$:
\begin{subequations}
\begin{equation}
\label{eq:p_transport}
\parderiv{p_i}t=\coll_i[p]=\sum_{\myatop{j=1}{j\neq i}}^N
\coll_{ij}[p],
\end{equation}
\begin{equation}
\label{eq:collijp0}
\coll_{ij}[p]=\frac{\sigma^2}3\int_{\RR^6}\int_{\bbS^2}\BV n\cdot(\BV
w-\BV v )\Hside\big(\BV n\cdot(\BV w-\BV v)\big)\left(\|\BV v'\|^2
-\|\BV v\|^2\right)f_i(\BV v)f_j(\BV w)\dif\BV n\dif\BV v\dif\BV w,
\end{equation}
\end{subequations}
where we changed $(\BV v',\BV w')\to(\BV v,\BV w)$ in the integral for
$f_{ij}(\BV v',\BV w')$. Substituting \eqref{eq:vw} into
\eqref{eq:collijp0} yields
\begin{equation}
\|\BV v'\|^2-\|\BV v\|^2=\|\BV v+\BV n^2(\BV w-\BV v)\|^2-\|\BV v\|^2
=\big(\BV n\cdot(\BV v+\BV w)\big)\big(\BV n \cdot(\BV w-\BV v)\big),
\end{equation}
and subsequently the collision integral is written as
\begin{equation}
\coll_{ij}[p]=\frac{\sigma^2}3\int_{\RR^6}\int_{\bbS^2}\big(\BV n\cdot
(\BV v+\BV w)\big)\big(\BV n\cdot(\BV w-\BV v)\big)^2\Hside\big(\BV
n\cdot(\BV w-\BV v)\big)f_i(\BV v)f_j(\BV w)\dif\BV n\dif\BV v\dif\BV
w.
\end{equation}
With the help of \eqref{eq:int_dn}, the integral over $\dif\BV n$
alone is
\begin{equation}
\int_{\bbS^2}\big(\BV n\cdot(\BV v+\BV w)\big)\big(\BV n\cdot(\BV
w-\BV v)\big)^2\Hside\big(\BV n\cdot(\BV w-\BV v)\big)\dif\BV n=
\frac\pi 2\|\BV w-\BV v\|\left(\|\BV w\|^2-\|\BV v\|^2\right),
\end{equation}
The collision integral subsequently becomes
\begin{equation}
\label{eq:collijp}
\coll_{ij}[p]=\frac{\pi\sigma^2}6\int_{\RR^6}\|\BV w-\BV v\|\left(\|
\BV w\|^2-\|\BV v\|^2\right)f_i(\BV v)f_j(\BV w)\dif\BV v\dif\BV w.
\end{equation}
According to the assumptions above, \eqref{eq:f_G} is set to
\begin{equation}
\label{eq:f_eG}
f_i(\BV v)=\frac{\rho^{5/2}}{(2\pi)^{3/2}\det(\BM P_i)^{1/2}}\exp
\left(-\frac\rho 2\BM P_i^{-1}:\BV v^2\right),
\end{equation}
i.e.~the spheres are only different in their pressure matrices $\BM
P_i$. With \eqref{eq:f_eG}, the collision integral \eqref{eq:collijp},
in the leading order with respect to $p_j-p_i$, is
\begin{equation}
\label{eq:collijp2}
\coll_{ij}[p]=\frac{8\sigma^2}3\sqrt{\frac{\pi\rho}2(p_i+p_j)}(p_j-p_i
).
\end{equation}
The calculation of \eqref{eq:collijp2} from \eqref{eq:collijp} is
given in the Appendix. For sufficiently small fluctuations,
$(p_i+p_j)/2$ can be replaced with $p=\rho\theta$, so that
\eqref{eq:collijp2} becomes
\begin{equation}
\coll_{ij}[p]=\frac{8\sigma^2\rho\sqrt{\pi\theta}}3(p_j-p_i).
\end{equation}
The total collision integral $\coll_i[p]$ in \eqref{eq:p_transport}
becomes
\begin{multline}
\coll_i[p]=\sum_{\myatop{j=1}{j\neq i}}^N\coll_{ij}[p]=\frac{8\sigma^2
  \rho\sqrt{\pi\theta}}3\sum_{\myatop{j=1}{j\neq i}}^N(p_j-p_i)=\frac{
  8\sigma^2\rho\sqrt{\pi\theta}}3\Bigg(\sum_{j=1}^Np_j-Np_i\Bigg)\\=
\frac{8N\sigma^2\rho\sqrt{\pi\theta}}3(\bar p-p_i),
\end{multline}
where we introduced the average pressure $\bar p$ via
\begin{equation}
\bar p=\frac 1{3N}\sum_{i=1}^N\trace(\BM P_i)=\frac 1N\sum_{i=1}^N
p_i.
\end{equation}
As above for the momentum, we eliminate $N$ by rescaling $\rho\to
Nm\rho$, where $m$ is the mass of each sphere:
\begin{equation}
\coll_i[p]=\frac{8\sigma^2\rho\sqrt{\pi\theta}}{3m}(\bar p-p_i).
\end{equation}
Remarkably, the pressure fluctuations are damped at the same rate as
those of the momentum in \eqref{eq:damping_rate}.

\section{Discussion}

It is now clear that the absence of the momentum and pressure damping
in the Boltzmann collision integral is the consequence of the
i.i.d.-assumption (i.e.~a presumed symmetry), and not an inherent
property of the integral itself. Due to the conservation of momentum
and kinetic energy during collisions, spheres can only exchange
them. However, since the spheres are i.i.d.~and have the same average
energy, there is no reason why one sphere statistically gains the
momentum or energy and another loses it, and, therefore, their average
momenta and energies remain same.  Once this symmetry is upset, the
equilibration of the momentum and pressure is revealed.

We note that \eqref{eq:damping_rate} can be viewed as the maximal
practical decay rate, which applies to small ``thermal noise''
momentum and pressure fluctuations.  For the fluctuations occurring on
a larger spatial scale, the effective decay rate will be lower, due to
the screening effects (namely, $N$ will no longer be the total number
of spheres, but rather the number of spheres ``within reach''), which
will affect the mass density scaling for $\rho$ in
\eqref{eq:damping_rate}.

The result appears to be a contradiction against the compressible
Euler/Navier--Stokes equations, as derived from the Boltzmann
equation. However, it is not necessarily a contradiction, because the
momentum and pressure decay applies to small random fluctuations
around the equilibrium (i.e.~``thermal noise''), whereas shock wave
structures are neither small, nor random. More likely, the momentum
and pressure damping manifests in slow, subsonic flows, where it is
known from observations that pressure is indeed equilibrated
(e.g.~convection).

For small perturbations $p'$ around the background pressure $p$, the
Euler pressure equation (see, e.g.~\cite[Section~2.1]{Gols}),
appropriately damped via \eqref{eq:damping_rate}, becomes
\begin{equation}
\Dderiv{p'}t+\frac 53p\nabla\cdot\BV u=-\frac{8\sigma^2}{3m} \rho
\sqrt{\pi\theta}p'.
\end{equation}
Applying the same time-scale separation principle as in the derivation
of the Newton law of viscosity \cite[pp.~371--372]{Gra} and setting
$p'$ to its steady state yields
\begin{equation}
p'=-\frac{5m\sqrt\theta}{8\sqrt\pi\sigma^2}\nabla\cdot\BV u,\qquad
\text{or}\qquad\nabla p'=-\nabla\left(\frac{5m\sqrt\theta}{8\sqrt\pi
  \sigma^2}\nabla\cdot\BV u\right).
\end{equation}
The small-scale pressure gradient $\nabla p'$ enters the Euler
momentum equation, which reveals that the coefficient in the
right-hand side is the second (or ``bulk'') viscosity:
\begin{equation}
\zeta=\frac{5m\sqrt\theta}{8\sqrt\pi\sigma^2}.
\end{equation}
The second viscosity $\zeta$ is twice as large as the dynamic
viscosity of the hard sphere collisions \cite[Eq.~(5.33)]{Gra}.

For fluctuations of larger spatial size (e.g.~turbulence), the second
viscosity will be larger, since it is reciprocal to the pressure decay
rate \eqref{eq:damping_rate}, which will be lower, as mentioned
above. This may be related to the concept of ``eddy viscosity'', first
suggested by Boussinesq \cite{Bou}.

In recent works \cite{Abr22,Abr23,Abr24,Abr25,Abr26,Abr27}, the author
proposed the theory of turbulence formation, which is based on the
observation of the pressure equilibration, so that the pressure
gradient in the momentum equation weakens. When the pressure gradient
is small enough, the van der Waals effect (the second virial
coefficient of the equation of state of the gas) becomes the leading
order forcing effect in the momentum equation, creating turbulent
dynamics. There is a possibility that the current finding may help
explain the molecular-kinetic reason behind the observed pressure
equilibration.

\appendix

\section{Computation of the collision integrals}

\paragraph{\bf Computation of the momentum collision integral.}

With \eqref{eq:f_ui}, the momentum collision integral in
\eqref{eq:colliju} becomes
\begin{equation}
\coll_{ij}[\BV u]=\frac{\sigma^2\rho^5}{16\pi^2p^3}\int_{\RR^6}\|\BV w
-\BV v\|(\BV w-\BV v)\exp\left(-\frac\rho{2p}\left( \|\BV v-\BV u_i
\|^2+\|\BV w-\BV u_j\|^2\right)\right)\dif\BV v\dif\BV w.
\end{equation}
We now make the following change of variables:
\begin{equation}
\label{eq:qr}
\BV v-\BV u_i=\sqrt{\frac p{2\rho}}(\BV q-\BV r),\qquad \BV w-\BV u_j=
\sqrt{\frac p{2\rho}}(\BV q+\BV r),\qquad\dif\BV v\dif\BV w=\left(
\frac p\rho\right)^3\dif\BV q\dif\BV r.
\end{equation}
The collision integral becomes
\begin{equation}
\coll_{ij}[\BV u]=\frac{\sigma^2\rho}{16\pi^2}\int_{\RR^6}\left\|
\sqrt{2p}\BV r+\sqrt\rho\Delta\BV u_{ij}\right\|\left(\sqrt{2 p}\BV
r+\sqrt\rho\Delta\BV u_{ij}\right)\exp\left(-\frac{\|\BV q\|^2 +\|\BV
  r\|^2}2\right)\dif\BV q\dif\BV r,
\end{equation}
where $\Delta\BV u_{ij}=\BV u_j-\BV u_i$. Here, observe that
\begin{equation}
\frac 1{(2\pi)^{3/2}}\int_{\RR^3}\exp\left(-\frac{\|\BV q\|^2}2\right)
\dif\BV q=1,
\end{equation}
and, therefore, the collision integral becomes
\begin{equation}
\coll_{ij}[\BV u]=\frac{\sigma^2\rho}{4\sqrt{2\pi}}\int_{\RR^3}\left\|
\sqrt{2p}\BV r+\sqrt\rho\Delta\BV u_{ij}\right\|\left(\sqrt{2p}\BV r+
\sqrt\rho\Delta\BV u_{ij}\right)\exp\left(-\frac{\|\BV r\|^2}2\right)
\dif\BV r.
\end{equation}
Next, we observe that $\coll_{ij}[\BV u]$ depends smoothly on
$\Delta\BV u_{ij}$, and vanishes when $\Delta\BV u_{ij}=\BV 0$.
Therefore, the leading order term in $\Delta\BV u_{ij}$ is linear,
with the coefficient computed by differentiating $\coll_{ij}[\BV u]$
in $\Delta\BV u_{ij}$ at zero:
\begin{equation}
\left.\parderiv{\coll_{ij}[\BV u]}{\Delta\BV u_{ij}}\right|_{\Delta\BV
  u_{ij}=\BV 0}=\frac{\sigma^2\rho}4\sqrt{\frac{\rho p}\pi}\int_{\RR^3
}\left(\|\BV r\|\BM I+\frac{\BV r^2}{\|\BV r\|}\right)\exp\left(-
\frac{\|\BV r\|^2}2\right)\dif\BV r.
\end{equation}
The integral in $\dif\BV r$ alone is
\begin{equation}
\int_{\RR^3} \left(\|\BV r\|\BM I+\frac{\BV r^2}{\|\BV r\|}\right)
\exp\left(- \frac{\|\BV r\|^2}2\right)\dif\BV r=\frac{32\pi}3\BM I,
\end{equation}
which can be computed by switching to the spherical coordinates.
Therefore,
\begin{equation}
\left.\parderiv{\coll_{ij}[\BV u]}{\Delta\BV u_{ij}}\right|_{\Delta\BV
  u_{ij}=\BV 0}=\frac{8\sigma^2\sqrt{\pi\rho p}}3\rho\BM I,
\end{equation}
and, subsequently,
\begin{equation}
\coll_{ij}[\BV u]=\frac{8\sigma^2\sqrt{\pi\rho p}}3\rho\Delta\BV
u_{ij}+O(\|\Delta\BV u_{ij}\|^2).
\end{equation}
Discarding the higher-order term $O(\|\Delta\BV u_{ij}\|^2)$ yields
\eqref{eq:colliju2}.

\paragraph{\bf Computation of the pressure collision integral.}

With \eqref{eq:f_eG}, the pressure collision integral
\eqref{eq:collijp} becomes
\begin{multline}
\coll_{ij}[p]=\frac{\sigma^2\rho^5}{48\pi^2(\det(\BM P_i)\det(\BM P_j)
  )^{1/2}}\int_{\RR^6}(\|\BV w\|^2-\|\BV v\|^2)\|\BV w-\BV v\|\\\exp
\left(-\frac\rho 2\left(\BM P_i^{-1}:\BV v^2+\BM P_j^{-1}:\BV w^2
\right)\right)\dif\BV v\dif\BV w.
\end{multline}
Observe that $\BM P_i$ and $\BM P_j$ are symmetric and positive
definite, and thus $\BM P_i^{1/2}$ and $\BM P_j^{1/2}$ are defined
uniquely in the sense of diagonalization via eigenvalues and
eigenvectors. Therefore, we change the variables of integration as
\begin{equation}
\BV v=\rho^{-1/2}\BM P_i^{1/2}\BV a,\qquad\BV w=\rho^{-1/2}\BM
P_j^{1/2} \BV b.
\end{equation}
In the new variables, the collision integral becomes
\begin{equation}
\label{eq:collijp_app}
\coll_{ij}[p]=\frac{\sigma^2\rho^{1/2}}{48\pi^2}\int_{\RR^6}\left(\BM
P_j:\BV b^2-\BM P_i:\BV a^2\right)\|\BM P_j^{1/2}\BV b-\BM P_i^{1/2}
\BV a\|\exp\left(-\frac{\|\BV a\|^2+\|\BV b \|^2}2\right)\dif\BV
a\dif\BV b.
\end{equation}
In order to estimate the integral above, we need to expand the square
root in powers of $\BV a$ and $\BV b$. We introduce the new quantities
$p_{ij}$, $\BM S_i$ and $\BM S_j$ via
\begin{equation}
\label{eq:pS}
p_{ij}=\frac{p_i+p_j}2,\qquad\BM P_i=p_{ij}(\BM I+\BM S_i),\qquad \BM
P_j=p_{ij}(\BM I+\BM S_j).
\end{equation}
According to the assumptions made above, we only need to retain the
terms linear in $\BM S_i$ or $\BM S_j$. Let $\BV\Lambda_i$ be the
diagonal matrix of eigenvalues of $\BM S_i$, and $\BM E_i$ be the
matrix of its eigenvectors. Then, the matrix of eigenvalues of $\BM
P_i$ is $p_{ij}(\BM I+\BV\Lambda_i)$, while the matrix of eigenvectors
is the same. Subsequently, $\BM P_i^{1/2}$ can be expressed via
\begin{multline}
\BM P_i^{1/2}=p_{ij}^{1/2}\BM E_i(\BM I+\BV\Lambda_i)^{1/2}\BM E_i^{-1
}=p_{ij}^{1/2}\BM E_i\bigg(\BM I+\frac 12\BV\Lambda_i+O(\|\BV
\Lambda_i\|^2)\bigg)\BM E_i^{-1}\\=p_{ij}^{1/2}\left(\BM I+\frac 12 \BM
S_i\right)+O(\|\BM S_i\|^2).
\end{multline}
The same expansion obviously applies to $\BM P_j$ and $\BM S_j$. In
the new variables, we express
\begin{subequations}
\begin{equation}
\label{eq:factor1}
\BM P_j:\BV b^2-\BM P_i:\BV a^2=p_{ij}\left(\|\BV b\|^2-\|\BV a\|^2
+\BM S_j:\BV b^2-\BM S_i:\BV a^2\right),
\end{equation}
\begin{equation}
\label{eq:factor2}
\|\BM P_j^{1/2}\BV b-\BM P_i^{1/2}\BV a\|=p_{ij}^{1/2}\bigg(\|\BV b-
\BV a\|+\frac{(\BV b-\BV a)^T(\BM S_j\BV b-\BM S_j\BV a)}{2\|\BV b-
  \BV a\|}\bigg)+O(\|\BM S\|^2),
\end{equation}
\end{subequations}
and the product of \eqref{eq:factor1} and \eqref{eq:factor2} is
\begin{multline}
\left(\BM P_j:\BV b^2-\BM P_i:\BV a^2\right)\|\BM P_j^{1/2}\BV b-\BM
P_i^{1/2}\BV a\|=p_{ij}^{3/2}\bigg(\|\BV b-\BV a\|(\|\BV b\|^2-\|\BV
a\|^2)\\+\|\BV b-\BV a\|\left(\BM S_j:\BV b^2-\BM S_i:\BV a^2\right)+(
\|\BV b\|^2-\|\BV a\|^2)\frac{(\BV b-\BV a)^T(\BM S_j\BV b-\BM S_j\BV
  a)}{2\|\BV b- \BV a\|}\bigg)+O(\|\BM S\|^2).
\end{multline}
Next, we make the same change of variables as in \eqref{eq:qr}. With
respect to $\BV a$ and $\BV b$, it translates into
\begin{equation}
\BV a=\frac{\BV q-\BV r}{\sqrt 2},\qquad\BV b=\frac{\BV q+\BV r}{\sqrt
  2},\qquad\dif\BV a\dif\BV b=\dif\BV q\dif\BV r.
\end{equation}
Substituting the new variables into the collision integral
\eqref{eq:collijp_app}, and discarding the terms which cancel out
during the integration due to the odd powers of $\BV q$ and $\BV r$,
we arrive at
\begin{multline}
\int_{\RR ^6}\left(\BM P_j:\BV b^2-\BM P_i:\BV a^2\right)\|\BM P_j^{1/
  2}\BV b-\BM P_i^{1/2}\BV a\|\exp\left(-\frac{\|\BV a\|^2+\|\BV b
  \|^2}2\right)\dif\BV a\dif\BV b\\=\frac{p_{ij}^{3/2}}{\sqrt 2}
\int_{\RR^6}\left(\|\BV r\|(\BM S_j-\BM S_i):(\BV q^2+\BV r^2)+(\BV
r^T\BV q)\frac{\BV r^T(\BM S_j-\BM S_i)\BV q}{\|\BV r\|}\right)\exp
\left(-\frac{\|\BV q\|^2+\|\BV r\|^2}2\right)\dif\BV q\dif\BV r\\+O(
\|\BM S\|^2).
\end{multline}
To integrate in $\dif\BV q$, we observe that
\begin{equation}
\frac 1{(2\pi)^{3/2}}\int_{\RR^3}\exp\left(-\frac{\|\BV q\|^2}2\right)
\dif\BV q=1,\qquad\frac 1{(2\pi)^{3/2}}\int_{\RR^3}\BV q^2\exp\left(-
\frac{\|\BV q\|^2}2\right)\dif\BV q=\BM I,
\end{equation}
which transforms the collision integral into
\begin{multline}
\coll_{ij}[p]=\frac{\sigma^2p_{ij}}{24}\sqrt{\frac{\rho p_{ij}}\pi}
\int_{\RR^6}\bigg(\|\BV r\|(\BM S_j-\BM S_i):(\BM I+\BV r^2)+\frac{
  \BV r^T(\BM S_j-\BM S_i)\BV r}{\|\BV r\|}\bigg)\exp\left(-\frac{
  \|\BV r\|^2}2\right)\dif\BV r\\+O(\|\BM S\|^2).
\end{multline}
To complete the integration in $\dif\BV r$, we observe that
\begin{equation}
\int_{\RR^3}\|\BV r\|\exp\left(-\frac{\|\BV r\|^2}2\right)\dif\BV r=
8\pi,\qquad\int_{\RR^3}\left(\|\BV r\|+\frac 1{\|\BV r\|}\right)\BV
r^2\exp\left(-\frac{\|\BV r\|^2}2\right)\dif\BV r=\frac{40\pi}3\BM I,
\end{equation}
where the integrals are computed by switching to the spherical
coordinates. Upon substitution, we arrive at
\begin{multline}
\coll_{ij}[p]=\frac 89\sigma^2p_{ij}\sqrt{\pi\rho p_{ij}}\trace(\BM
S_j-\BM S_i)+O(\|\BM S\|^2)\\=\frac 89\sigma^2\sqrt{\pi\rho p_{ij}}
\trace(\BM P_j-\BM P_i)+O(\|\BM S\|^2)=\frac 83\sigma^2\sqrt{\frac{
    \pi\rho}2 (p_i+p_j)}(p_j-p_i)+O(\|\BM S\|^2),
\end{multline}
where we make use of \eqref{eq:rho_u_P} and \eqref{eq:pS}. Discarding
the higher-order term $O(\|\BM S\|^2)$ yields \eqref{eq:collijp2}.

\end{document}